\documentclass[aps,prd,twocolumn,nofootinbib]{revtex4-2}
\usepackage{graphicx} 
\usepackage{dcolumn}
\usepackage{bm}
\usepackage{amsmath}
\usepackage{orcidlink}
\usepackage{appendix}

\newcommand{\beq}{\begin{equation}}
\newcommand{\eeq}{\end{equation}}
\newcommand{\beqs}{\begin{eqnarray}}
\newcommand{\eeqs}{\end{eqnarray}}

\begin{document}

\title{Lepton Flavor and Lepton Number Violating Pion, Kaon, and Tau Decays involving Neutrinos}

\author{Douglas A. Bryman\,\orcidlink{0000-0002-9691-0775}}
\email{doug@triumf.ca}
\affiliation{Department of Physics and Astronomy, University of British 
Columbia, Vancouver British Columbia, V6T 1Z1, Canada}
\affiliation{TRIUMF, 4004 Wesbrook Mall, Vancouver, British Columbia V6T
  2A3, Canada} 
  \author{Robert Shrock\,\orcidlink{0000-0001-6541-0893}}
\email{robert.shrock@stonybrook.edu}
\affiliation{C. N. Yang Institute for Theoretical Physics and 
Department of Physics and Astronomy, \\
Stony Brook University, Stony Brook, NY 11794, USA }

\begin{abstract}
Using comparisons of measurements and Standard Model  predictions for the branching ratios of  pion, kaon, and tau decays,  indirect limits are obtained for $\pi \to \mu \nu_{x \mu} $, $\pi \to e \nu_{xe} $, $K \to \mu \nu_{x\mu} $, $K \to e \nu_{xe} $, $\tau \to \pi \nu_{x\tau} $, $\tau \to  K \nu_{x\tau} $ 
and $\tau \to \pi(K) \pi \nu_{x\tau} $ decays, where $\nu_{xe},\nu_{x\mu}$, and $\nu_{x\tau}$ are any  neutrinos or antineutrinos not consistent with lepton flavor conservation and/or number conservation.
  
\end{abstract}
\maketitle

\section{Introduction}
The non-conservation of lepton flavor has been firmly established by
the observation of neutrino oscillations, which also implies charged current
lepton  flavor  violation (LFV).  
In the Standard Model (SM)
extended to include massive neutrinos, the branching ratios for neutrinoless LFV decays such as
$\mu \to e \gamma$, 
$\mu \to ee\bar e$, and 
$\tau \to \ell \gamma$, 
where $\ell=e,\mu$, are many orders of magnitude below
the level where they could be observed in existing or planned
experiments.
\cite{Marciano:1977wx,Lee:1977qz,Petcov:1976ff,Bilenky:1977du,Lee:1977tib}.  
Neutrinoless double beta decay is a lepton number violating (LNV) reaction which, if  observed, could provide evidence of the Majorana nature of the neutrino.
Searches for these decays and related
LFV and LNV processes are of  fundamental  interest as probes of physics
beyond the SM (BSM) and are being pursued vigorously.

The present analysis will focus on constraining certain other processes which are  not  present in the SM and would involve LFV and/or LNV. 
These include  pion decays  $\pi^+ \to e^+ \nu_{xe}$ and $\pi^+ \to \mu^+ \nu_{x\mu} $, kaon decays
$K^+ \to e^+ \nu_{xe}$ and $K^+ \to \mu^+ \nu_{x\mu} $, and tau decays
 $\tau^- \to \pi^- \nu_{x\tau} $, $\tau^- \to K^- \nu_{x\tau}$, $\tau^- \to \pi^- \pi^0 \nu_{x\tau}$,
 $\tau^- \to \pi^0 K^- \nu_{x\tau}$, and 
 $\tau^- \to \pi^- \overline{K^0} \nu_{x\tau}$ 
 where $\nu_{xe},\nu_{x\mu}$, and $\nu_{x\tau}$ are any known  neutrinos or antineutrinos not allowed in these decays by lepton flavor or number conservation. The decays like $\pi^+ \to e^+ \bar\nu_{xe}$, 
 $\pi^+ \to \mu^+ \bar\nu_{x\mu}$ violate total lepton number as $|\Delta L|=2$ processes. Effective Lagrangians that could give rise
 to these may be separately constrained by the stringent upper limits on neutrinoless nuclear double beta decays and on $|\Delta L|=2$ meson decays such as $K^+ \to \pi^- \mu^+\mu^+$ and $K^+ \to \pi^- \mu^+ e^+$ (\cite{NA62:2019eax,NA62:2021zxl} and references therein).
 Neutrino oscillation experiments which searched for  LFV processes $\pi^+ \to \mu^+ \nu_e$ and $K^+ \to \mu^+ \nu_e$, and LNV decays $\pi^+ \to \mu^+ \overline\nu_e$ and $K^+ \to \mu^+ \overline\nu_e$ were reported by Cooper-Sarkar \textit{et al.}\cite{Cooper-Sarkar:1981bam} and Lyons \textit{et al.}\cite{Lyons:1981xs}.
The current  upper bounds (90\% c.l.\footnote{All  upper limits in this work 
  are given at the 90\% confidence level.}) on two-body 
 LFV and LNV  $\pi$ and $K$ decay branching ratios (BR) involving neutrinos are listed in Table \ref{tab:clfv_decays}. 

\begin{table}
  \caption{Upper limits 
      on the branching ratios for two-body LFV and  LNV $\pi$ and $K$  decays involving neutrinos.}
\begin{center}
\begin{tabular}{|c|c|c|} \hline\hline
  BR(decay) & Upper Limit & Reference\\ \hline
 $BR(\pi^+ \to \mu^+ \nu_e)$ & $8 \times 10^{-3}$ & \cite{Cooper-Sarkar:1981bam} \\ 
 $BR(\pi^+ \to \mu^+ \overline\nu_e)$ & $1.5 \times 10^{-3}$  & \cite{Cooper-Sarkar:1981bam} \\ 
 $BR(K^+ \to \mu^+ \nu_e)$ & $4 \times 10^{-3}$ & \cite{Lyons:1981xs} \\ 
 $BR(K^+ \to \mu^+ \overline\nu_e)$ & $ 3.3 \times 10^{-3}$  &  \cite{Cooper-Sarkar:1981bam} \\ 
\hline\hline
\end{tabular}
\end{center}
\label{tab:clfv_decays}
\end{table}

Comparisons of measurements and SM predictions for $\pi,K,\tau$ and other particle decays have long been used to search for evidence of BSM effects such as lepton flavor universality violations and sterile neutrinos 
(e.g. see \cite{Bryman:2019bjg, deGouvea:2015euy, Arroyo-Urena:2021dfe}).
In the following,  measurements and SM  predictions for the branching ratios of  pion, kaon, and tau decays are used to extract indirect  limits for  processes involving neutrinos or antineutrinos  not consistent with lepton flavor and number conservation. The analysis to be given is phenomenological in nature, without reference to specific BSM theories. 
A complementary 
approach that has been pursued is to hypothesize explicit BSM interactions, e.g., in the context of dark matter models in which 
the dark matter has interactions with neutrinos 
(see, e.g., \cite{Dev:2025tdv} and references therein).  Some earlier related work includes \cite{Deppisch:2020oyx,Bolton:2019wta}.

\section{\texorpdfstring{$\pi$~Decays} { } }
\label{PI}

\subsection{\texorpdfstring{$\pi \to \mu \nu_{x\mu}$} { } }
\label{pimu}

In addition to the limits from explicit searches for pion decays $\pi^+ \to \mu^+ \nu_e$  and $\pi^+ \to \mu^+ \overline\nu_e$ indicated in Table ~\ref{tab:clfv_decays}, it is possible to infer limits on the branching ratio of $\pi^+ \to \mu^+ \nu_{x \mu}$ decays by comparing measurements of neutrino-induced reactions with expectations in detectors 
designed to determine  the flux for neutrino oscillation experiments and to measure neutrino cross sections.  
Such detectors are located near the hadron production targets so that neutrino oscillations occur at negligible rates.

At JPARC, the T2K\cite{T2K:2019jwa}  experiment has constrained 
the neutrino flux at the near detector, 280 m from the production target, with an uncertainty estimated to be $5\%$ at the $\nu_\mu$ flux  peak\cite{T2K:2023smv}; $\pi^+ \to \mu^+ \nu_\mu$ decay is estimated to be the source of  
95\%
of the muon neutrinos\cite{Vladisavljevic:2019nfm}.

At Fermilab, the NuMI beam\cite{NOvA:2021eqi} is a 96\%
pure muon-neutrino beam  with  $\nu_\mu$ energies ranging from one to a few GeV produced by incident 120 GeV protons striking a target.  Muon neutrinos from 
$\pi^+\to \mu^+ \nu_\mu$ decays are estimated to be the source of 87\% of the $\nu_\mu$ beam\cite{Grover:2013xte} with 12\% coming from kaon decays\cite{Grover:2013xte}.
Comparison of  observations of neutrino-induced muon production at the NOvA\cite{NOvA:2018gge} experiment's near detector, located 1 km from the NuMI production target, to the predicted $\nu_\mu$ flux  indicates better than 5\% agreement between the data and the NOvA-tuned prediction.

The MINERvA\cite{MINERvA:2021csy}  experiment, located in the NuMI beam 1 km from the production target, measures 
neutrino nucleus interactions.
To determine the uncertainty in the $\nu_\mu$ flux, MINERvA measured precisely known purely leptonic processes 
$\nu_\mu-e$ elastic scattering\cite{MINERvA:2022vmb,MINERvA:2019hhc} and inverse muon decay reactions 
$\nu_\mu e\to \mu \nu_e$\cite{MINERvA:2021dhf} which constrain the high energy neutrino spectrum. 
For both $\nu_\mu e$\cite{MINERvA:2019hhc} and $\overline \nu_\mu e$\cite{MINERvA:2022vmb} elastic scattering measurements, MINERvA reported observing consistency with SM predictions but with somewhat fewer events than predicted resulting in an overall  $\nu_\mu$ flux uncertainty of $MU=3.3\%$ \cite{MINERvA:2022vmb}. 
Here, it is assumed that there is nominal agreement between data and observation, and  the full flux uncertainty is assigned to $\pi^+\to \mu^+ \nu_\mu$ decay.

If there were an additional decay channel 
$\pi^+ \to \mu^+ \nu_{x\mu}$ available, the observed flux (OF) would be reduced compared to the expected flux (EF) since the only available channels other than $\pi\to\mu$ decay,  $\pi\to e \nu_e$ and $\pi^+ \to \pi^0 e^+ \nu_e$,  are greatly suppressed i.e. EF is proportional to 
$BR_{SM}(\pi^+\to\mu^+ \nu_\mu)\approx 1$. 
The total rate for $\pi\to\mu \nu$ decay would then be 
\beq
\label{gammatot}
\Gamma_{\pi\to\mu}=\Gamma(\pi^+\to\mu^+\nu_{\mu})+\Gamma(\pi^+\to\mu^+\nu_{x\mu}) ,
\eeq
where $\Gamma_{\pi\to\mu} \tau_\pi$ is equivalent to $BR_{SM}(\pi^+\to\mu^+\nu_\mu)$, $\Gamma(\pi^+\to\mu^+\nu_{\mu})$ is the observed rate, and $\Gamma(\pi^+\to\mu^+\nu_{x\mu})=\Gamma_{\nu_{x\mu}}$ is a hypothetical BSM rate for $\pi^+\to\mu^+\nu_{x\mu}$ decays.
A  conservative  upper limit\cite{Feldman:1997qc} for the  ratio of the expected flux (EF) to the observed flux (OF), 
$FR=\frac{EF}{OF}$,
can be found  using the constraint $FR-1\geq0$. Using the MINERvA $\nu_\mu$ flux uncertainty $MU$ results in 
\beq
\label{FR1}
FR<1.054. \ 
\eeq

FR can also be expressed as the ratio of the SM expectation for the rate $\Gamma_{SM}(\pi^+\to\mu^+\nu_\mu)=BR(\pi^+\to\mu^+\nu_\mu)/\tau_\pi$ to  $\Gamma(\pi^+\to\mu^+\nu_\mu)$  :
\beq
\label{FR2}
\begin{split}
FR = \frac{\Gamma_{SM}(\pi^+\to\mu^+\nu_\mu)}{\Gamma(\pi^+\to\mu^+\nu_\mu)} 
\\
=\frac{\Gamma_{SM}(\pi^+\to\mu^+\nu_\mu)}{\Gamma_{\pi\to\mu}-\Gamma_{\nu_{x\mu}}}\ 
\\
=\frac{1}{1-\frac{BR(\pi^+\to\mu^+\nu_{x\mu})}{BR_{SM}(\pi^+\to\mu^+\nu_\mu)}}.\ 
\end{split}
\eeq
Then, using Equations ~\ref{FR1} and ~\ref{FR2} results in
\beq
\label{FR3}
BR( \pi^+\to\mu^+\nu_{x\mu})=\epsilon_{\pi\mu}<0.051 \ .
\eeq
Although this limit  is less restrictive than the limits in Table ~\ref{tab:clfv_decays} for $\nu_{x\mu} = \nu_e$ and $\overline\nu_e$, 
it applies to the additional cases $\nu_{x \mu} =\nu_\tau,  \overline\nu_\mu$ and $\overline\nu_\tau $.

\subsection{\texorpdfstring{$\pi \to e \nu_{xe}$} { } }
\label{PIe}
As discussed in Ref.~\cite{Bryman:2019bjg},  additional BSM  decay channels  in 
two-body leptonic $\pi$ decay  could cause a
deviation from the SM prediction for the ratio of 
branching ratios,
\beq
R^{(\pi)}_{e/\mu} \equiv 
\frac{BR(\pi^+ \to e^+\nu )}{BR(\pi^+ \to \mu^+\nu)}. \  
\label{rm}
\eeq
For example, such a deviation might constitute
an apparent violation of $e-\mu$ universality. 
 In the SM, this ratio is 
\beq
\begin{split}
R^{(\pi)}_{e/\mu,SM}& = \frac{m_e^2}{m_{\mu}^2} \, \Bigg [ 
\frac{1-\frac{m_e^2}{m_\pi^2}}
     {1-\frac{m_{\mu}^2}{m_\pi^2} } \Bigg ]^2 (1 + \delta_{RC}) \ , 
\label{rmsm}
\end{split}
\eeq
where $\delta_{RC}$ accounts for the  radiative corrections 
\cite{Marciano:1993sh,Cirigliano:2007ga,Cirigliano:2007xi} and
$m_p$ is the mass of particle $p$. 
The SM prediction\cite{Marciano:1993sh, Cirigliano:2007ga, Cirigliano:2007xi,Bryman:2011zz}  is
\beq
R^{(\pi)}_{e/\mu,SM} = (1.2352 \pm 0.0002) \times 10^{-4} \ . 
\label{rpi_emu_sm}
\eeq

The most  precise measurement of $R^{(\pi)}_{e/\mu}$ was reported by the PIENU experiment\cite{PiENu:2015seu}. 

\beqs
R^{(\pi)}_{e/\mu} &=& (1.2344 \pm 0.0023_{stat} \pm 0.0019_{syst} ) 
\times 10^{-4} \ . \cr\cr
&&
\label{rpi_emu_triumf}
\eeqs

Combined with earlier data, the
 average listed by the Particle Data Group (PDG)  is\cite{ParticleDataGroup:2024cfk}
 \footnote{Branching ratio measurements like the BR($\pi \to e \nu_e$)  include decays with low energy $\gamma$'s\cite{ParticleDataGroup:2024cfk}.}
\beqs
R^{(\pi)}_{e/\mu} &=& (1.2327 \pm 0.0023) \times 10^{-4} \ . 
\label{rpi_emu}
\eeqs

The ratio of the measured branching fractions 
 to the SM prediction is
\beq
\bar R^{(\pi)}_{e/\mu} \equiv \frac{R^{(\pi)}_{e/\mu}} {R^{(\pi)}_{e/\mu ,SM}}  = 0.9980 \pm 0.0019 \  
\label{rbar_pi_emu}
\eeq
 which shows excellent agreement of experiments with the SM expectation $\bar R^{(\pi)}_{e/\mu}=1$  and has a limit\cite{Feldman:1997qc} 
\beq
\bar R^{(\pi)}_{e/\mu} < 1.0015.  
\label{rbar_lim_pi_emu}
\eeq

Considering additional non-SM neutrino contributions to $\pi^+\to e^+ \nu$,
 $\bar R^{(\pi)}_{e/\mu}$ can be expressed as
\beq
\bar R^{(\pi)}_{e/\mu} = 
\frac{\frac{A+\epsilon_{\pi e}}{B}}{\frac{A}{B}} \  =
1+\epsilon_{\pi e}/A \  
\label{rbar_pie_excess}
\eeq
where $A=BR(\pi^+ \to e^+\nu_e)_{SM}$ and $B=BR(\pi^+ \to \mu^+\nu_{\mu})_{SM}$, 
$\epsilon_{\pi e}$ is the branching fraction for decays $\pi^+ \to e^+\nu_{xe}$, and  
$\nu_{xe}$  is  any  neutrino or antineutrino  not allowed by lepton flavor or number conservation; here, $\nu_{xe} = \nu_\mu, \nu_\tau, \overline\nu_e,  \overline\nu_\mu,  \overline\nu_\tau $. 
In Equation ~\ref{rbar_pie_excess}, additional non-SM contributions to $\pi^+\to \mu^+ \nu$ decay are not explicitly accounted for since the number of $\pi^+\to\mu^+$ decays observed remains the same even if non-SM processes involving $\nu_{x\mu}$ are present.
Solving equations ~\ref{rbar_lim_pi_emu} and \ref{rbar_pie_excess} for $\epsilon_{\pi e}$ 
results in a limit on the 
excess branching ratio contributions   
\begin{equation}
 BR(\pi^+\to e^+ \nu_{xe}) =
 \epsilon_{\pi e}< 1.8 \times 10^{-7}. 
\label{lim_pie}
\end{equation}
    

\section{\texorpdfstring{$K$} { } Decays}
\label{K}

\subsection{\texorpdfstring{$K \to \mu \nu_{x\mu}$} { } }
\label{Kmu}

The ratio of decay rates for $K^+ \to \mu^+ \nu_\mu $  and $\pi^+ \to \mu^+ \nu_\mu $ decays was given by Marciano\cite{Marciano:2004uf} as
\beq
\begin{split}
S^A_{SM}&\equiv\frac{\Gamma(K^+ \to \mu^+ \nu_\mu )}{\Gamma(\pi^+ \to \mu^+ \nu_\mu )} \\
&=\bigg (\frac{|V_{us}|}{|V_{ud}|} \bigg)^2 \bigg (\frac{f_{K}}{f{\pi}}\bigg )^2 \frac{m_K}{m_\pi} \, \Bigg [ 
\frac{1-\frac{m_{\mu}^2}{m_K^2}}
     {1-\frac{m_{\mu}^2}{m_\pi^2} } \Bigg ]^2 (1 + \delta_{EM})\ , 
\label{rasm}
\end{split}
\eeq
where $\delta_{EM}$ is the electromagnetic (EM) radiative correction; an updated value of $\delta_{EM}=-0.0069\pm0.0017$ was calculated along with an isospin breaking correction $\delta_{SU(2)}$ by Cirigliano and Neufeld\cite{Cirigliano:2011tm}.  In Equation ~\ref{rasm}, $V_{ij}$ is the quark mixing  matrix (CKM) element for quarks $i,j$, and $f_K$ and $f_\pi$ are the kaon and pion decay constants.

The SM predicted branching ratio for $K^+ \to \mu^+ \nu_\mu $ is 
\beq
\begin{split}
BR(K^+ \to \mu^+ \nu_\mu )_{SM}&=\frac{\tau_K}{\tau_\pi}S^A_{SM} BR(\pi^+ \to \mu^+ \nu_\mu)_{SM} \\
&= 0.6514 \pm0.0086 
\label{km2sm}
\end{split}
\eeq
where $\tau_p$ is the lifetime of particle $p$.
In Equation ~\ref{km2sm},  the values quoted by the PDG\cite{ParticleDataGroup:2024cfk} are used for  $BR(\pi^+ \to \mu^+ \nu)$ and $|V_{ud}|=0.97367\pm0.00032$ based on super-allowed beta decays. The ratio of kaon and pion decay constants $\frac{f_{K}}{f{\pi}}=1.1934\pm0.0019$ including isospin breaking effects is based on lattice calculations\cite{FlavourLatticeAveragingGroupFLAG:2024oxs}(see also \cite{Cirigliano:2022yyo}). In addition, the SM assumption of 
CKM unitarity was used to obtain $|V_{us}|^2=1-|V_{ud}|^2$ (using the fact that the $|V_{ub}|^2$ term can be neglected here).

Dominated by a measurement by the KLOE 
collaboration\cite{KLOE:2005xes},   
the PDG value\cite{ParticleDataGroup:2024cfk} for the $K^+ \to \mu^+ \nu_\mu$  branching ratio is 
\beq
BR(K^+ \to \mu^+ \nu)=0.6356\pm 0.0011. \
\eeq
 The ratio of the measured branching ratio to the SM value is 
\beq
\bar R^{(K)}_{\mu2} \equiv\frac{BR(K^+ \to \mu^+ \nu )}{BR(K^+ \to \mu^+ \nu_\mu )_{SM}} = 0.976 \pm 0.013 < 1.006.\  
\label{rbar_Kmu}
\eeq

Including additional non-SM neutrino contributions, 
$\bar R^{(K)}_{\mu2}$ can be expressed as 
\beq
\bar R^{(K)}_{\mu2} = 1+\epsilon_{K \mu}/C \  
\label{rbar_Kmu_excess}
\eeq
where C =BR($K^+ \to \mu^+\nu_{\mu})_{SM}$ and $\epsilon_{K \mu}$ is the branching ratio for $K^+ \to \mu^+\nu_{x\mu}$ decay.
Using Equations \ref{rbar_Kmu} and \ref{rbar_Kmu_excess} 
results in 
excess branching ratio contributions
\begin{equation}
 BR(K^+\to \mu^+ \nu_{x \mu}) =
 \epsilon_{K \mu}< 3.7\times 10^{-3} \ . 
\label{lim_Kmu}
\end{equation}
This limit is similar to those  in Table~\ref{tab:clfv_decays} for $\nu_{x \mu} = \nu_e$ and $\overline \nu_e$.

\subsection{\texorpdfstring{$K \to e \nu_{xe}$} { } }
\label{Ke}

For the ratio of branching ratios of  two-body leptonic kaon decays
\beq
R^{(K)}_{e/\mu} \equiv 
\frac{BR(K^+ \to e^+\nu )}{BR(K^+ \to \mu^+\nu)}  \  
\label{rmK}
\eeq
 the SM prediction\cite{Marciano:1993sh, Cirigliano:2007ga, Cirigliano:2007xi} is
\beq
R^{(K)}_{e/\mu,SM} = (2.477 \pm 0.001) \times 10^{-5}  \ . 
\label{rk_emu_sm}
\eeq
The PDG average experimental value\cite{ParticleDataGroup:2024cfk}, dominated by the NA62 experiment
measurement\cite{NA62:2012lny}, is 
\beq
R^{(K)}_{e/\mu} = (2.488 \pm 0.009) \times 10^{-5}  \  
\label{rk_emu}
\eeq
in agreement with the SM prediction, as shown by
\beq
\bar R^{(K)}_{e/\mu} \equiv \frac{R^{(K)}_{e/\mu}} {R^{(K)}_{e/\mu ,SM}}= 1.0044 \pm 0.0037<1.010\ . 
\label{rbar_K_emu}
\eeq

Allowing for additional non-SM neutrino contributions 
to either or both decays in
Equation ~\ref{rmK},
$\bar R^{(K)}_{e/\mu}$ can be expressed as
\beq
\bar R^{(K)}_{e/\mu} = \frac{1+\epsilon_{K e}/D}{1+\epsilon_{K \mu}/C} \  
\label{rbar_Kemu_excess}
\eeq
where $D=BR(K^+ \to e^+\nu_{e})_{SM}$ and $\epsilon_{K e}$ is the branching fraction for decays $K^+ \to e^+\nu_{x e}$. 
This case differs from that of $R^{(\pi)}_{e/\mu}$ 
assuming that the total rate for $K^+\to\mu^+ \nu$ decay is
\beq
\label{gammatotK}
\begin{split}
\Gamma_{K\to\mu}=\Gamma(K^+\to\mu^+\nu_{\mu})_{SM}+\Gamma(K^+\to\mu^+\nu_{x\mu})\\
\geq\Gamma(K^+\to\mu^+\nu_{\mu})_{SM}.\
\end{split}
\eeq

Solving Equations \ref{rbar_K_emu} and \ref{rbar_Kemu_excess} using the limit on $\epsilon_{K \mu}$ from 
Equation \ref{lim_Kmu}
results in 
excess branching ratio contributions
\begin{equation}
 BR(K^+\to e^+ \nu_{xe}) =
 \epsilon_{K e}< 2.6 \times 10^{-7}. \  
\label{lim_Ke}
\end{equation}

\section{\texorpdfstring{$\tau$}{ } Decays}
\label{Tau}
The SM  ratio of decay rates for $\tau^- \to M^- \nu_\tau$  and $M^- \to \mu^- \overline\nu_\mu$ is\cite{Decker:1994kw,Decker:1994ea}

\beq
\begin{split}
S^{M}_{\tau, SM} &\equiv\frac{\Gamma(\tau^- \to M^- \nu_\tau)}{\Gamma(M^- \to \mu^- \overline\nu_\mu)}\\
&=
\frac{1}{2} \frac{m_\tau^3}{m_M m_\mu^2} \, \Bigg [ 
\frac{1-\frac{m_M^2}{m_\tau^2}}
     {1-\frac{m_{\mu}^2}{m_M^2} } \Bigg ]^2 (1 + \delta^\tau_{M,RC}) \ , 
\label{tau_rmsm}
\end{split}
\eeq
where M=$\pi,K$. Most recently, the radiative corrections, $\delta^\tau_{M,RC}$, were calculated to be 
\cite{Arroyo-Urena:2021dfe,Arroyo-Urena:2021nil} 
$\delta^\tau_{\pi,RC}=0.18 \pm 0.57 \%$  and  $\delta^\tau_{K,RC}=0.97 \pm 0.58 \%$. The SM branching ratio prediction for $\tau \to M \nu_\tau$ is then 
\beq
BR(\tau^-\to M^- \nu_\tau)_{SM}=
\frac{\tau_\tau}{\tau_M} S^{M}_{\tau, SM} BR(M^-\to\mu^- \overline\nu_\mu)_{SM}
\eeq
resulting in 
\beq
BR(\tau^- \to \pi^- \nu_\tau)_{SM}=0.1090\pm 0.0006 
\eeq
and 
\beq
BR(\tau^- \to K^- \nu_\tau)_{SM}=0.00734\pm 0.00011. 
\eeq
The branching ratio for $\tau^- \to \pi^- \nu$ is most accurately measured by the ALEPH collaboration\cite{ALEPH:2005qgp}  
\footnote{The $\tau$ measurements are presented for $\tau^-$ decays but application to the charge-conjugate states is implied\cite{ALEPH:2005qgp}.} as 
\beq
BR(\tau^- \to \pi^- \nu)=0.1082\pm 0.0005. 
\eeq
For $\tau^- \to K^- \nu$ decays, fits to data from several experiments are obtained  by the HFLAV group \cite{ParticleDataGroup:2024cfk,HeavyFlavorAveragingGroupHFLAV:2024ctg} resulting in
\beq
BR(\tau^- \to K^- \nu)=0.00697\pm 0.00010. 
\eeq
Taking the ratio of the measured and SM branching ratios 
%
$\bar R_{\tau/M} \equiv \frac{BR(\tau\to M\nu)}
                                        {BR(\tau\to M\nu_\tau)_{SM}}$
%
results in the limits\cite{Feldman:1997qc}
\beq
\bar R_{\tau/\pi} = 0.993\pm 0.008<1.006
\label{rbar_taupi}
\eeq
and
\beq
\bar R_{\tau/K} =0.949\pm 0.019<1.006.
\label{rbar_tauK}
\eeq

Following a similar procedure  to that of  Section ~\ref{Kmu} with  $E=BR(\tau^- \to \pi^-\nu_{\tau})_{SM}$,  and $F=BR(\tau^-\to K^- \nu_{\tau})_{SM}$ gives
\beq
\bar R_{\tau/\pi} =1+\epsilon_{\tau \pi}/E\  
\label{rbar_taupi_excess}
\eeq
and
\beq
\bar R_{\tau/K} = 1+\epsilon_{\tau K}/F\  
\label{rbar_tauK_excess}
\eeq
where $\epsilon_{\tau \pi}$ is the branching fraction for decays $\tau^- \to \pi^-\nu_{x\tau} $, 
$\epsilon_{\tau K}$ is the branching fraction for decays $\tau^- \to K^-\nu_{x\tau} $,
and 
$\nu_{x \tau}$ is any  neutrino or antineutrino  not allowed by lepton flavor or number 
conservation i.e. $\nu_{x \tau} =  \nu_e, \nu_\mu, \overline\nu_e,  \overline\nu_\mu,  \overline\nu_\tau $.
Equations \ref{rbar_taupi} and \ref{rbar_taupi_excess}, and 
Equations \ref{rbar_tauK} and \ref{rbar_tauK_excess}
result in the 
excess branching ratio contributions
\begin{equation}
 BR(\tau^- \to \pi^- \nu_{x \tau}) =
 \epsilon_{\tau \pi}< 6.7 \times 10^{-4} \  
\label{lim_taupi}
\end{equation}
and
\begin{equation}
 BR(\tau^- \to K^- \nu_{x \tau}) =
 \epsilon_{\tau K}< 4.1 \times 10^{-5}. \  
\label{lim_tauK}
\end{equation}

For $\tau^- \to \pi^- \pi^0 \nu_\tau$,  $\tau^- \to \pi^0 K^-\nu_\tau$, and $\tau^- \to \pi^- \overline{K}^0 \nu_\tau$ decays the SM branching ratios given by Pich\cite{Pich:2013lsa} are
\beq
BR(\tau^- \to \pi^- \pi^0 \nu_\tau)_{SM}=0.2494\pm 0.0025,
\eeq
\beq
BR(\tau^- \to \pi^0 K^- \nu_\tau)_{SM}=(4.71\pm 0.18) \times 10^{-3},
\eeq
and 
\beq
BR(\tau^- \to \pi^- \overline{K^0} \nu_\tau)_{SM}=(8.57\pm 0.30) \times 10^{-3}.
\eeq
The PDG experimental values\cite{ParticleDataGroup:2024cfk} are
\beq
BR(\tau^- \to \pi^- \pi^0 \nu_\tau)=0.2549\pm 0.0009, 
\eeq
\beq
BR(\tau^- \to \pi^0 K^- \nu_{\tau})=(4.33\pm 0.15) \times 10^{-3},
\eeq
and 
\beq
BR(\tau^- \to \pi^- \overline{K^0}  \nu_\tau)=(8.38\pm 0.14) \times 10^{-3}.
\eeq
Analyses similar to those presented above result in 
\begin{equation}
 BR(\tau^- \to \pi^- \pi^0\nu_{x \tau}) =
 \epsilon_{\tau \pi \pi}< 9.9 \times 10^{-3}, 
\label{lim_taupipi}
\end{equation}
\begin{equation}
 BR(\tau^- \to \pi^0 K^- \nu_{x\tau})=
 \epsilon_{\tau \pi K^-}< 1.1 \times 10^{-4}, 
\label{lim_taupiK}
\end{equation}
and
\begin{equation}
 BR(\tau^- \to \pi^- \overline{K^0} \nu_{x\tau}) =
 \epsilon_{\tau \pi\overline{K^0}}< 3.6 \times 10^{-4}. 
\label{lim_taupiKbar}
\end{equation}

\section{Summary}

Table ~\ref{tab:new_clfv_decays} summarizes the indirect limits  found  for the branching ratios of  the decays $ \pi^+  \to \mu^+ \nu_{x\mu} $, $\pi^+  \to e^+ \nu_{xe} $, $ K^+ \to \mu^+ \nu_{x\mu} $ , $K^+  \to e^+ \nu_{xe} $, 
   $\tau^- \to \pi^- \nu_{x\tau} $, $\tau^- \to K^- \nu_{x\tau} $
   $\tau^- \to \pi^- \pi^0\nu_{x \tau}$, $\tau^- \to K^- \pi^0 \nu_{x\tau}$, and $\tau^- \to \pi^- \overline{K^0} \nu_{x\tau}$
   where $\nu_{xp}$ is any  neutrino or antineutrino  not allowed by lepton flavor or number conservation with $p=e,\mu,\tau$. 
   The limits  are derived under the  assumption that other types of BSM effects such as  heavy sterile neutrinos\cite{Bryman:2019bjg} are absent at the levels probed.
    The  limits found would be relevant for decays involving $\nu_x'$ representing a light  neutral weakly interacting spin-1/2 fermion or anti-fermion such as a hypothetical dark sector fermion. 
    
    The limits listed in Table ~\ref{tab:clfv_decays}  may  be further investigated (e.g., \cite{Alves:2024djc}).
    Sensitivity to  the LFV and LNV  pion and kaon decays  considered may  be improved if more precise  measurements are made 
    of neutrino fluxes from $\pi^+/K^+ \to \mu^+ \nu_\mu$ decays using  new  techniques like tagged neutrino beams\cite{Baratto-Roldan:2024bxk,ENUBET:2024mtr,Acerbi:2025wzo}, and by 
    neutrino oscillation experiments such as  Hyper-Kamiokande\cite{Kose:2025bun}  and DUNE\cite{Perez-Molina:2026vex}. Improvements would also be made by having more precise measurements 
    of the branching ratios considered above e.g. by  PIONEER\cite{PIONEER:2022yag} 
     for pions, NA62\cite{NA62:2012lny,Akmete:2026aax} for kaons, and Belle II\cite{Belle-II:2025wpi} for taus.  

\begin{table}
  \caption{Upper limits on branching ratios for  LFV and  LNV $\pi$, $K$ and $\tau$ decays involving neutrinos where $\nu_{xe} = \nu_\mu, \nu_\tau, \overline\nu_e,  \overline\nu_\mu,  \overline\nu_\tau $, $\nu_{x\mu} = \nu_e, \nu_\tau, \overline\nu_e,  \overline\nu_\mu,\overline\nu_\tau $, and $\nu_{x\tau} = \nu_e, \nu_\mu, \overline\nu_e,  \overline\nu_\mu, \overline\nu_\tau $. }
\begin{center}
\begin{tabular}{|c|c|} \hline\hline
  $BR$(decay) & Upper Limit \\ \hline
 $BR(\pi^+ \to \mu^+ \nu_{x \mu})$ & $5.1\times 10^{-2}$ \\ 
 $BR(\pi^+ \to e^+ \nu_{xe})$ & $1.8 \times 10^{-7}$ \\ 
 $BR(K^+ \to \mu^+ \nu_{x\mu})$ & $ 3.7 \times 10^{-3}$ \\ 
 $BR(K^+ \to e^+ \nu_{xe})$ & $ 2.6 \times 10^{-7}$ \\ 
  $BR(\tau^- \to \pi^- \nu_{x\tau})$& $ 6.7 \times 10^{-4}$ \\ 
$BR(\tau^- \to K^- \nu_{x\tau}) $& $ 4.1 \times 10^{-5}$ \\ 
$BR(\tau^- \to \pi^- \pi^0\nu_{x \tau})$& $9.9\times 10^{-3}$ \\
$BR(\tau^- \to \pi^0 K^- \nu_{x\tau}$& $ 1.1 \times 10^{-4}$\\
$BR(\tau^- \to \pi^- \overline{K^0} \nu_{x\tau})$& $3.6 \times 10^{-4}$\\
 
\hline\hline
\end{tabular}
\end{center}
\label{tab:new_clfv_decays}
\end{table}

\begin{acknowledgments}

The support of D.B, by  the Natural Sciences and Engineering Research Council of Canada (NSERC) through Grants SAPPJ-2023-00035 and SAPPJ-2024-00027 and R.S. by the U. S. National Science Foundation through grant PHY-22-10533 is gratefully acknowledged.

\end{acknowledgments}

\newpage
\bibliographystyle{unsrt}
\bibliography{References}

\end{document}